\documentclass[aps,prl,reprint,superscriptaddress,groupedaddress,amsmath,amssymb]{revtex4-2}
\usepackage[T1]{fontenc}
\usepackage[utf8]{inputenc}
\usepackage{graphicx}
\usepackage{bm}
\usepackage{color}
\definecolor{darkblue}{rgb}{0, 0, 0.601562}
\definecolor{darkred}{rgb}{0.601562, 0, 0}
\usepackage[colorlinks=true,urlcolor=darkblue,citecolor=darkblue,linkcolor=darkred]{hyperref}

\newcommand{\be}{\begin{equation}}
\newcommand{\ee}{\end{equation}}
\newcommand{\bea}{\begin{eqnarray}}
\newcommand{\eea}{\end{eqnarray}}
\newcommand{\tphi}{\tilde\phi_c}
\newcommand{\pc}{\phi_c}

\begin{document}
\title{Quantum Schrödinger Bridges for Bosons}

\author{Henri Orland}
\affiliation{Universit\'e Paris-Saclay, CNRS, CEA, Institut de Physique
Th\'{e}orique, 91191 Gif-sur-Yvette, France}
\affiliation{Department of Physics, School of Sciences, Great Bay University,
Dongguan, Guangdong 523000, China}
\date{\today}

\begin{abstract}
A Schrödinger bridge is the most probable evolution of a probability
distribution between prescribed initial and final distributions. We generalize
it to interacting quantum bosons. For a large number of particles, a
coherent-state functional integral yields forward and backward Hartree-like
equations with mixed boundary conditions, solved by a Sinkhorn-type algorithm.
The intermediate density is the weak value of the density operator, which is a
complex object, accessible experimentally. The approximation is exact to leading order in the number of
bosons. With a contact interaction, the quantum
bridge responds to repulsion opposite to its classical counterpart and appears
to survive beyond the classical spinodal instability.
\end{abstract}

\maketitle

In 1931, Schrödinger asked the following question \cite{Schrod1,Schrod2,Chetrite}:
an ensemble of Brownian particles has density $w_i(r)$ at time $0$, and is
observed with density $w_f(r)$ at time $t_f$. What is its most probable density
$w(r,t)$ at intermediate times? The answer, the \emph{Schrödinger bridge}, is
given by a forward and a backward diffusion equation coupled through their
boundary conditions \cite{Fortet,Beurling,Jamison}. It is equivalently the
minimizer of the relative entropy \cite{KL} of the path measure under two
marginal constraints \cite{Follmer,Leonard}, a stochastic control problem
\cite{DaiPra,CGP16,CGP21}, and entropy-regularized optimal transport
\cite{TM,SP}, efficiently solved by the Sinkhorn algorithm \cite{Sink,Conv}.
This has led to applications in statistical physics \cite{SP}, rare-event
sampling \cite{TP}, optimal transport \cite{OT,CV}, data assimilation
\cite{Reich}, generative modeling \cite{ML,DeBortoli,Shi}, cell biology
\cite{Schiebinger} and finance \cite{finan}. The structure of the Schrödinger
system also underlies Nelson's stochastic mechanics \cite{Nelson} and 
Euclidean quantum mechanics \cite{Zambrini}. Bridges between density
matrices have also been studied \cite{PT10,GP15}. Interacting classical particles
were treated in a mean-field approach \cite{backhoff,hernandez,chen} and by
field theory \cite{Orl25}.

Here we pose Schrödinger's question for $N$ interacting \emph{quantum} bosons:
given that their positions are sampled from $w_i$ at $t=0$ and from $w_f$ at
$t_f$, what is the intermediate density? We show that, for large $N$, the
problem reduces to a pair of nonlinear Schrödinger equations with mixed
boundary conditions, and that the intermediate density is the weak value of the
density operator \cite{aharon88}, to prevent projection of the state of the system at intermediate times. Its real part can be negative, and it responds
to interactions very differently from the classical bridge.

\textit{Formulation.}---Consider $N$ bosons of mass $m$ with Hamiltonian
$H=\sum_i[-\frac{\hbar^2}{2m}\nabla_i^2+U(r_i)]+\frac12\sum_{i\neq j}v(r_i-r_j)$.
The initial and final states are the symmetric localized states
$|\Phi_{i}\rangle=|r^{(i)}_1,\ldots,r^{(i)}_N\rangle$ and
$|\Phi_{f}\rangle=|r^{(f)}_1,\ldots,r^{(f)}_N\rangle$, with points sampled from
$w_i$ and $w_f$, so that the one-body densities are
$\rho_{i,f}(r)=\sum_k\delta(r-r^{(i,f)}_k)\simeq Nw_{i,f}(r)$. The transition
amplitude is ${\cal A}=\langle\Phi_f|e^{-iHt_f/\hbar}|\Phi_i\rangle$. We now turn to the second quantization formalism.
With
bosonic field operators, $[\Psi(r),\Psi^\dagger(r')]=\delta(r-r')$, the
Hamiltonian in normal order reads
\bea
H(\Psi^\dagger,\Psi)&=&\int dr\,\Psi^\dagger(r)\Big(-\frac{\hbar^2}{2m}\nabla^2+U(r)\Big)\Psi(r)\nonumber\\
&&+\frac12\int dr\,dr'\,\Psi^\dagger(r)\Psi^\dagger(r')\nonumber\\
&&\times v(r-r')\,\Psi(r')\Psi(r).
\label{hamiltonian}
\eea
Using coherent state functional integrals \cite{Neg_HO,Orl25}, the amplitude reads
\bea
{\cal A}&=&\int{\cal D}(\phi^*,\phi)\,\exp\Big\{-\int dr\,\phi^*(r,0)\phi(r,0)\nonumber\\
&&+\frac{i}{\hbar}\int_0^{t_f}\!dt\Big[\int dr\,\phi^*i\hbar\partial_t\phi
-H(\phi^*,\phi)\Big]\Big\}\nonumber\\
&&\times\prod_{k=1}^N\phi(r^{(f)}_k,t_f)\prod_{l=1}^N\phi^*(r^{(i)}_l,0),
\label{ampcs}
\eea
where $\phi^*,\phi$ are complex conjugate fields and $H(\phi^*,\phi)$ is (\ref{hamiltonian}) evaluated on these fields. The
boundary term depends on the samples only through $\rho_i$ and $\rho_f$:
\bea
&&\prod_{k=1}^N\phi(r^{(f)}_k,t_f)\prod_{l=1}^N\phi^*(r^{(i)}_l,0)\nonumber\\
&&\quad=\exp\Big\{\int dr\,\big[\rho_f\ln\phi(r,t_f)+\rho_i\ln\phi^*(r,0)\big]\Big\}\nonumber\\
&&\quad=\exp\Big\{N\!\int dr\,\big[w_f\ln\phi(r,t_f)+w_i\ln\phi^*(r,0)\big]\Big\}.
\label{boundary}
\eea
For $N\to\infty$ the sampling fluctuations only contribute $O(\sqrt N)$ to the
exponent, and $\rho_{i,f}=Nw_{i,f}$ can be taken as continuous. The amplitude
between the densities $\rho_i$ and $\rho_f$ is thus
\bea
&&{\cal A}(\rho_f,t_f|\rho_i,0)=\int{\cal D}(\phi^*,\phi)\,\exp\Big\{-\int dr\,\phi^*(r,0)\phi(r,0)\nonumber\\
&&\quad+\frac{i}{\hbar}\int_0^{t_f}\!dt\!\int dr\,\phi^*\Big(i\hbar\partial_t
+\frac{\hbar^2}{2m}\nabla^2-U\Big)\phi\nonumber\\
&&\quad-\frac{i}{2\hbar}\int_0^{t_f}\!dt\!\int dr\,dr'\,|\phi(r,t)|^2v(r-r')|\phi(r',t)|^2\nonumber\\
&&\quad+\int dr\,\big[\rho_f\ln\phi(r,t_f)+\rho_i\ln\phi^*(r,0)\big]\Big\}.
\label{proba0}
\eea
This functional integral can be approximated using the Saddle-Point Approximation (SPA).
Rescaling
$\phi\to\sqrt N\phi$, with the mean-field scaling $v\to v/N$, gives
${\cal A}=e^{N\ln N}\int{\cal D}(\phi^*,\phi)\,e^{-N{\cal S}[\phi^*,\phi]}$,
where ${\cal S}$ is independent of $N$. The saddle-point approximation is
thus exact to leading order in $N$, with corrections of order $\ln N$ from
Gaussian fluctuations, provided the dominant saddle point is isolated
\cite{SM}. In the case where the interaction term does not scale like $1/N$, the SPA is not exact, but it provides a useful approximation that can be a starting point for a systematic expansion (loop expansion).
Comparisons with exact permanents for free bosons and with exact
$N$-body calculations for small $N$ are left for a longer version of this work.

At the saddle point, $\phi$ and $\phi^*$ need not be taken as complex conjugates, and become two \emph{independent} fields
$\pc$ and $\tphi$, which obey
\bea
\Big(i\hbar\partial_t+\frac{\hbar^{2}}{2m}\nabla^{2}-U-v*c\Big)\pc&=&0,\label{eq:sp1}\\
\Big(-i\hbar\partial_t+\frac{\hbar^{2}}{2m}\nabla^{2}-U-v*c\Big)\tphi&=&0,\label{eq:sp2}
\eea
with $c=\tphi\pc$, $(v*c)(r)=\int dr'v(r-r')c(r',t)$, and the mixed boundary
conditions
\be
\pc(r,0)=\frac{\rho_{i}(r)}{\tphi(r,0)},\qquad
\tphi(r,t_{f})=\frac{\rho_{f}(r)}{\pc(r,t_f)}.
\label{BC}
\ee
These are time-dependent Hartree equations in which the density $|\phi|^2$ is
replaced by $c$, with $\pc$ propagating forward from $t=0$ and $\tphi$ backward
from $t_f$. They imply the continuity equation $\partial_tc+\nabla\cdot j=0$,
$j=\frac{\hbar}{2mi}(\tphi\nabla\pc-\pc\nabla\tphi)$, with $c(r,0)=\rho_i$,
$c(r,t_f)=\rho_f$ and $\int dr\,c=N$. The amplitude at the saddle point is
\bea
\ln{\cal A}&=&-N+\frac{i}{2\hbar}\int_0^{t_f}\!dt\!\int dr\,dr'\,c(r,t)v(r-r')c(r',t)\nonumber\\
&&+\int dr\big[\rho_f\ln\pc(r,t_f)+\rho_i\ln\tphi(r,0)\big].
\label{amp1}
\eea

\textit{Weak values.}---The physical meaning of $c$ follows by adding a source
$\int dr\,h(r,t)\Psi^\dagger\Psi$ to $H$ and taking a derivative at $h=0$. We see that $i\hbar\,\delta\ln{\cal A}/\delta
h(r,t)|_{h=0} = c(r,t)$ is the weak value \cite{aharon88}
\be
\frac{\langle\Phi_f|e^{-\frac{i}{\hbar}(t_f-t)H}\Psi^\dagger(r)\Psi(r)
e^{-\frac{i}{\hbar}tH}|\Phi_i\rangle}{\langle\Phi_f|e^{-\frac{i}{\hbar}t_fH}|\Phi_i\rangle}=c(r,t),
\ee
this equality holding at the SPA. The intermediate density is therefore the
weak value of the density, pre-selected in $\Phi_i$ and post-selected in
$\Phi_f$, and not a conditional probability, which would describe a projective
measurement at time $t$ \cite{ABL}. It is complex and its real part satisfies the
boundary conditions and the continuity equation, and is the average shift of a
weakly coupled pointer, while its imaginary part shifts the conjugate pointer
variable \cite{wiseman07,kocsis11}. Since post-selection can favor rare
events, $\mathrm{Re}\,c$ need not be positive.

\begin{figure*}
\includegraphics[width=0.9\textwidth]{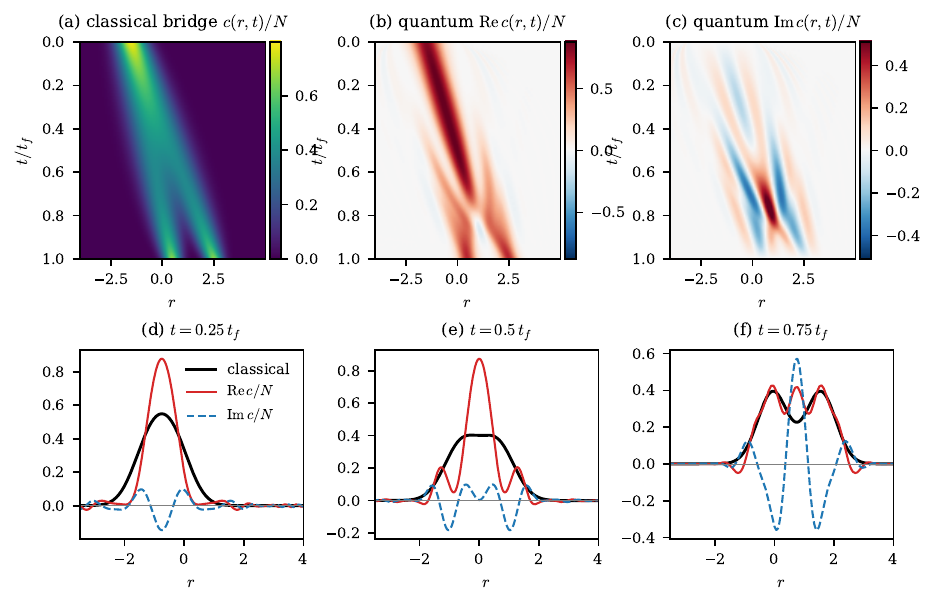}
\caption{Free bosons in 1D with continuous densities ($\hbar=m=1$, $t_f=1$,
$\lambda=9$): $w_i$ is a Gaussian centered at $-1.5$ with standard deviation
$0.5$ and $w_f$ a mixture of two
Gaussians centered at $0.5$ and $2.5$ with standard deviation $0.3$.. (a) Classical bridge (heat kernel). (b)
Real and (c) imaginary parts of the quantum weak value $c(x,t)/N$. (d)--(f)
Profiles at $t/t_f=1/4$, $1/2$, $3/4$.}
\label{fig:bridge}
\end{figure*}

\textit{Continuous densities.}---Figure~\ref{fig:bridge} shows the bridge for
free bosons in one dimension ($\hbar=m=1$), with $w_i$ a Gaussian and $w_f$ a
bimodal distribution. Equations (\ref{eq:sp1})--(\ref{BC}) are solved by a
continuous complex Sinkhorn iteration with spectral propagation. Real time is
reached with the $i\epsilon$ prescription $t\to te^{-i\theta}$, $\theta=10^{-3}$
(a detailed convergence study is left for a longer version). 
The relevant parameter is
$\lambda=mL^2/\hbar t_f$, with $L$ the transport distance (distance between the means of $w_i$ and $w_f$). 
The real part of
$c$ follows the classical path but is about twice as concentrated at $t_f/2$,
since quantum evolution does not diffuse, and it shows interference fringes:
$\int dx\,|\mathrm{Im}\,c|$ is $35\%$ of $\int dx\,|\mathrm{Re}\,c|$, and the negative
weight of $\mathrm{Re}\,c$ stays below $5\%$ of $N$. For long times
($\lambda\lesssim1$), we find that $\mathrm{Im}\,c$ becomes comparable to
$\mathrm{Re}\,c$, so that the weak value is then far from a probability
density.

\textit{Contact interaction.}---For $v=(g/N)\delta(x)$ and $U=0$, the
normalized fields obey the non-linear cubic Schr\"odinger equations: $\pm i\partial_t\phi=-\frac12\partial_x^2\phi+g\,c\,\phi$
[$\phi=\pc,\tphi$], with $\ln|{\cal A}|=N[\ln N-1+\Lambda_g]$ and
$\Lambda_g=\int dx [w_f\ln|\pc(x,t_f)|+w_i\ln|\tphi(x,0)|-\frac g2\int dt\,
{\rm Im}\,c^2(x,t)]$. We compare with the classical bridge of Brownian particles
with the same mean-field interaction \cite{Orl25}, $(\pm\partial_t-D\partial_x^2
-W)\phi=0$, $W=D\beta g\rho''+\frac{D\beta^2g^2}{4}\rho'^2+\frac{D\beta^2g^2}{2}
\rho\rho''$, with $\rho=\phi^*\phi$, $D=\hbar/2m$ and $\beta=1$. 
For a classical one-dimensional system of particles with such a contact potential, 
the Fokker-Planck equation  reads $\partial_t\rho=D\partial_x[(1+\beta g\rho)\partial_x
\rho]$ \cite{Dean,MT99}. It has a negative diffusion coefficient wherever
$\rho>1/(\beta|g|)$: this is the spinodal instability \cite{CH58,Cahn61}, and
the problem becomes ill-posed (unbound negative energy) for $g\lesssim-1.25$ here, since $\max w_i\simeq0.80$ then exceeds $1/(\beta|g|)$.

\begin{figure*}
\includegraphics[width=1.0\textwidth]{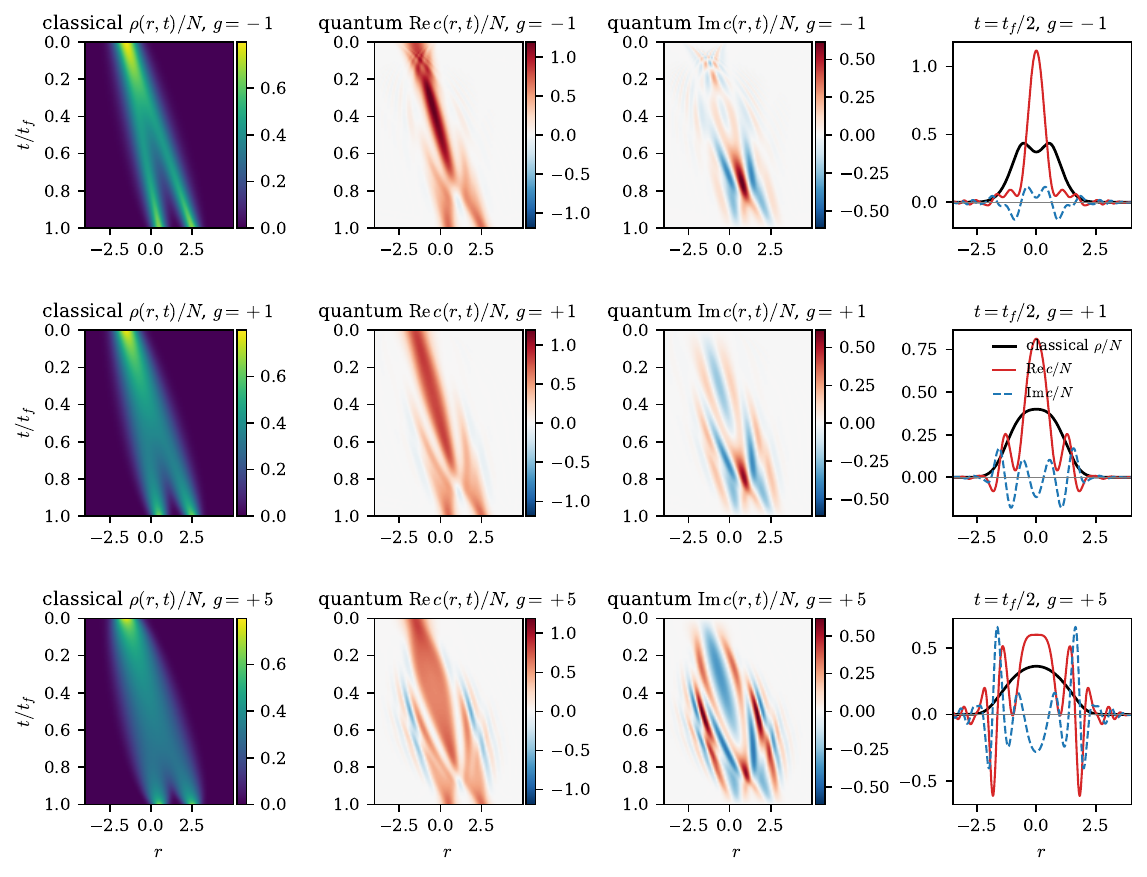}
\caption{Contact interaction $(g/N)\delta(x)$, same densities as in
Fig.~\ref{fig:bridge}. Rows: $g=-1,1,5$ (for $g=0$, see Fig.~\ref{fig:bridge}). Columns: classical bridge of
interacting Brownian particles \cite{Orl25} ($\beta=1$, $D=\hbar/2m$), real and
imaginary parts of the quantum $c(x,t)/N$, profiles at $t_f/2$. For $g=-1$, the
dominant quantum saddle point is shown.}
\label{fig:interacting}
\end{figure*}

The results (Fig.~\ref{fig:bridge}
for $g=0$ and Fig.~\ref{fig:interacting} for interacting cases) reveal three differences with the classical bridge. (i) Repulsion spreads the classical density (its variance at
$t_f/2$ increases from $0.70$ at $g=0$ to $0.93$ at $g=5$), but
\emph{contracts} $\mathrm{Re}\,c$ (variance from $0.41$ to $0.26$), which
develops strong negative fringes. In fact, the potential $g\,c$ is complex: its
real part acts as a force on the fields $\pc$ and $\tphi$, while its imaginary
part locally amplifies or damps them, so that repulsion does not simply push
the weight of $c$ outward. (ii) Weak
attraction concentrates both bridges, but the quantum one much more strongly
(variance $0.25$ against $0.65$ at $g=-1$). (iii) The quantum saddle-point
equations still have solutions beyond the classical spinodal, where no
classical bridge exists. For attraction, several saddle points may compete;
their detailed study is left for a longer version of this work.

\textit{Outlook.}---The quantum Schrödinger bridge is the weak value of the
density between pre- and post-selected configurations, a quantity accessible
to quantum-gas microscopes, which image individual atoms, combined with weak
probing between the two images, as in the weak measurement of photon
trajectories \cite{kocsis11}. Open questions include the meaning of the ill-conditioned
real-time limit $\theta\to0$, the selection of the
contributing saddle points by the steepest-descent structure, and extensions to traps and higher dimensions. The application to fermions is substantially more complicated and will be discussed in a forthcoming publication.
\begin{acknowledgments}
The author warmly thanks Kirone Mallick for enlightening discussions. 
He also gratefully acknowledges partial support from the National Natural Science
Foundation of China (NSFC, Grant No. W2541005), the Guangdong Provincial Key
Laboratory of Mathematical and Neural Dynamical Systems (Grant
No. 2024B1212010004), and a Distinguished Visiting Professorship at Great Bay
University, China.
\end{acknowledgments}

\section*{AI Use Disclosure}
The author used Claude Opus 5.5 (Anthropic), an AI assistant, during the
preparation of this manuscript. It was
used to assist in writing and debugging the numerical code used to produce the
figures. All scientific content, derivations, numerical results, and
conclusions are the author's own. The author reviewed every AI-assisted change
and takes full responsibility for the content of the paper.

\end{document}


\title{Supplemental Material for ``Quantum Schr\"odinger Bridges for Bosons''}
\author{Henri Orland}
\affiliation{Universit\'e Paris-Saclay, CNRS, CEA, Institut de Physique
Th\'{e}orique, 91191 Gif-sur-Yvette, France}
\affiliation{Department of Physics, School of Sciences, Great Bay University,
Dongguan, Guangdong 523000, China}
\maketitle
\setcounter{equation}{0}
\renewcommand{\theequation}{S\arabic{equation}}
\renewcommand{\thesection}{S\arabic{section}}
Equation numbers without the prefix S refer to the main text.

\section{Formalism}

\textit{Conditional probability and weak value.} The probability for the
system, prepared in $\Phi_i$ and found in $\Phi_f$ at $t_f$, to be found in a
symmetric configuration $|\Phi\rangle=|r_1,\ldots,r_N\rangle$ at time $t$ by a
projective measurement is given by the Aharonov-Bergmann-Lebowitz rule
\cite{ABL},
\be
{\cal P}(\Phi,t)=\frac{|\langle\Phi_f|e^{-\frac{i}{\hbar}(t_f-t)H}|\Phi\rangle|^2
|\langle\Phi|e^{-\frac{i}{\hbar}tH}|\Phi_i\rangle|^2}{\sum_{\Phi'}
|\langle\Phi_f|e^{-\frac{i}{\hbar}(t_f-t)H}|\Phi'\rangle|^2
|\langle\Phi'|e^{-\frac{i}{\hbar}tH}|\Phi_i\rangle|^2}.
\ee
The density obtained from this distribution corresponds to a strong
measurement, which disturbs the subsequent evolution. The functional
integral formulation of the main text instead gives the weak value of the
density, $c(r,t)$, which describes the unperturbed evolution between the two
boundary conditions.

\textit{Coherent-state representation.} Eq.~(2) of the main text
follows from the coherent-state path integral \cite{Neg_HO} as in
Ref.~\cite{Orl25}: the overlaps of the coherent states with the localized
states $|r_1,\ldots,r_N\rangle=\Psi^\dagger(r_1)\cdots\Psi^\dagger(r_N)|0\rangle$
give the product of boundary fields, which Eq.~(3) rewrites in
terms of the one-body densities.

\textit{Large-$N$ limit.} Rescaling $\phi\to\sqrt N\phi$, $\phi^*\to\sqrt N\phi^*$,
and assuming $v\to v/N$, the amplitude becomes
\be
\label{S2}
{\cal A}=e^{N\ln N}\int{\cal D}(\phi^*,\phi)\,e^{-N{\cal S}[\phi^*,\phi]},
\ee
\be
\label{S3}
{\cal S}=\int dr\,\phi^*\phi\big|_{t=0}-\frac{i}{\hbar}\int_0^{t_f}dt\Big[
\int dr\,\phi^*i\hbar\partial_t\phi-H(\phi^*,\phi)\Big]
-\int dr\,\big[w_f\ln\phi(r,t_f)+w_i\ln\phi^*(r,0)\big],
\ee
where $H$ contains the unscaled $v$.
Indeed, from Eq.~(4) of the main text, under rescaling, the one-body terms are multiplied by $N$,
and the two-body term, which contains four fields, is multiplied by $N^2$.
However, since the interaction is taken as $v/N$, the two-body term also scales as $N$, hence the form (\ref{S2}), with unscaled $v$ in Eq.~(\ref{S3}). Since ${\cal S}$ is
independent of $N$, the integral is dominated by its saddle-point, and $\ln{\cal
A}$ is exact to leading order in $N$, with $O(\ln N)$ corrections from Gaussian
fluctuations. 
Note that if the interaction does not follow the $1/N$ scaling, the saddle-point approximation is not exact, and, contrary to the Euclidean (imaginary) time case, it does not provide the most probable probability trajectory. However, it provides a natural point around which one can perform a systematic expansion (loop expansion).
The rescaling of the measure only contributes a field-independent
constant. When several saddle points exist, the one with the smallest
${\rm Re}\,{\cal S}$ dominates.

\textit{Amplitude at the saddle point.} Using Eqs.~(5) and (6) of the main text
in the exponent, the time-derivative and one-body terms cancel, leaving the
two-body term, and $-\int dr\,\tphi\pc|_{t=0}=-\int dr\,\rho_i=-N$. This gives
Eq.~(8) of the main text and the transition probability
\be
\ln P=-2N+\int dr\big[\rho_f\ln|\pc(r,t_f)|^2+\rho_i\ln|\tphi(r,0)|^2\big]
-\frac1\hbar\int_0^{t_f}dt\,{\rm Im}\int dr\,dr'\,c(r,t)v(r-r')c(r',t).
\ee
Note that $|\pc(r,t_f)|^2\neq\rho_f$ and $|\tphi(r,0)|^2\neq\rho_i$ in
general.

\textit{Free case.} For $U=v=0$, $\pc(r,t)=\int dr'G(r,t|r',0)\pc(r',0)$ and
$\tphi(r,t)=\int dr'\tphi(r',t_f)G(r',t_f|r,t)$, with
$G(r,t|r',t')=[m/2\pi i\hbar(t-t')]^{d/2}\exp[im(r-r')^2/2\hbar(t-t')]$, and
the boundary conditions become
$\rho_f(r)=\tphi(r,t_f)\int dr'G(r,t_f|r',0)\pc(r',0)$,
$\rho_i(r)=\pc(r,0)\int dr'\tphi(r',t_f)G(r',t_f|r,0)$, which have the form
of the classical Schrödinger system \cite{Schrod1,Schrod2} with the heat
kernel replaced by the Schrödinger propagator. For continuous densities, the
solution for $\rho_{i,f}=Nw_{i,f}$ is obtained from that for $w_{i,f}$ by
multiplying both fields by $\sqrt N$, and $\ln|{\cal A}|=N(\ln N-1+\Lambda)$,
with $\Lambda=\int dr[w_f\ln|\pc(r,t_f)|+w_i\ln|\tphi(r,0)|]$, invariant under
$\pc\to a\pc$, $\tphi\to\tphi/a$.